\documentclass[11pt,a4paper]{article}
\usepackage[utf8]{inputenc}
\usepackage[T1]{fontenc}
\usepackage{lmodern}
\usepackage[margin=2.4cm]{geometry}
\usepackage{amsmath,amssymb}
\usepackage{booktabs,array,tabularx,longtable}
\usepackage{graphicx}
\usepackage{enumitem}
\usepackage{microtype}
\usepackage{xcolor}
\usepackage{xurl}
\usepackage{listings}
\usepackage[tableposition=top]{caption}
\usepackage[numbers,sort&compress]{natbib}
\usepackage[pdftitle={Governing Model Weight Files},pdfauthor={Dr John J. O'Hare},pdfcreator={},pdfproducer={}]{hyperref}
\definecolor{navy0}{RGB}{22,54,92}
\hypersetup{colorlinks=true,linkcolor=navy0,citecolor=navy0,urlcolor=navy0}
\newcommand{\cl}[1]{\textsf{#1}}
\newcommand{\selvedgeVersion}{0.1.1}
\newif\ifselvedgereleased
\selvedgereleasedtrue

\title{Governing Model Weight Files:\\Identity, Declared Edits, Revision Records and a Runtime Watch}
\author{Dr John J. O'Hare\thanks{ORCID \href{https://orcid.org/0000-0001-5209-7754}{0000-0001-5209-7754}.}\\ \small DreamLab AI Consulting Ltd}
\date{December 2026}

\begin{document}
\maketitle

\begin{abstract}
Selvedge is a Rust toolkit for governing GGUF and safetensors model files. Its eight crates
cover file identity, weight statistics, reversible edits, approval history, experiment policies
and runtime monitoring. A manifest accounts for every byte. A reviewer can reconstruct a
patch from its declared request, check the candidate file and record the approval in an
unsigned ledger. A runtime watch records the controller's response to alarms on a simulated engine. We trace an
undeclared change from a file mismatch through rollback, then ask when an earlier
evaluation still justifies approval. Across 7680 synthetic decisions, a separate record of
case-level violations reproduced every fresh decision. Reusing the original verdict under
a stricter rule would have approved 671 proposals that failed a fresh check. We prove the
reuse criterion in Lean and test the released ledger separately. Selvedge makes no claim
to detect malicious weights.
\end{abstract}

\section{Introduction}
Many questions an auditor or incident responder asks about a served model file are questions of
record. Which bytes were approved? Which bytes changed, and were the changes the declared ones? Does
withdrawing a change restore the approved bytes? Has the approval history changed since a retained
head digest? What did the serving system do when something looked wrong? Selvedge gives specified
formats and tested tools for these questions; who approved a change needs signing, which it does
not do. Appendix~\ref{app:tests} lists tested claims such as \cl{I1} in Table~\ref{tab:claims}
and open engineering items such as \cl{R4} immediately below it.

A rollback also raises a question about evidence. Suppose a reviewer removes a test case
because its label was wrong. A previously rejected candidate might now pass. Conversely,
if a new policy disallows any change in correctness, a previously acceptable correction
can prevent approval. The two files can be identical to those in the earlier comparison.
The reviewer must establish which cases and which rule the decision covers.

\paragraph{Where the toolkit sits.} Two lines of results meet in it. \emph{Owned Edits}
\citep{ohare-owned-edits} treats a change to a shared model as a typed, gated, withdrawable edit
whose artefact a receiver can re-derive from a declared request, so the edit itself carries no
hidden capacity; what remains open is the base the edit is applied to. A companion study
\citep{ohare-forward-pass} plants inert payloads in ten feed-forward neurons of small language
models and measures, in an exploratory study, what a defender can do about weights that may
already carry one: the share of payloads with a flagged neuron exceeds that of matched random edits
in some cells, but the thresholds flag every model; excising what they flag does not neutralise the
payload; a runtime monitor that compares each neuron's activation with a recorded envelope separates
the payload model from its controls on triggered text, at a measured false-alarm rate, and whether
its alarms are specific to the trigger was not tested. Both lines need the same layer underneath: an identity for each file, a patch a
receiver can re-derive and check, a ledger that says which file is approved and can roll back to it,
and a record of what a runtime watch did. Section~\ref{sec:programme} sets out which result each part
supports, and which result changed the toolkit.

Contributions:
\begin{enumerate}[nosep]
\item byte-complete identity for GGUF files, and safetensors manifests checked against committed
vectors, from one reader crate tested on crafted input (Sections~\ref{sec:design}
and~\ref{sec:identity});
\item a patch format bound to its base file, with apply, invert, rebase and explain tested byte for
byte, and reproducible construction from a declared request (Section~\ref{sec:edits});
\item a revision ledger with three enforced rules, rollback and paired-evaluation receipts
(Section~\ref{sec:ledger});
\item a worked incident, generated by the released binary, from approval through an undeclared
change to rollback (Section~\ref{sec:incident});
\item a test of evidence reuse after rollback, with a Lean proof for case-by-case policies
and an exhaustive comparison using the released ledger (Section~\ref{sec:reuse});
\item weight statistics checked on constructed weights, reporting numbers without thresholds, and a
typed, canonically hashed contract for experiment policies (Sections~\ref{sec:audit}
and~\ref{sec:policy});
\item an envelope record and a watch controller whose faults end in a terminal state on a simulated
engine, with an append-only run record (Section~\ref{sec:runtime}).
\end{enumerate}

\paragraph{Terms.} GGUF is the single-file model format of llama.cpp; safetensors is a header plus
raw tensor bytes. F16 and BF16 are 16-bit floating-point types. Q8\_0 stores blocks of 32 weights as
8-bit integers with one F16 scale per block; K-quant and IQ are llama.cpp's lower-bit block types.
An MLP neuron is one hidden unit of a transformer block's feed-forward layer.

\section{Design}\label{sec:design}
\begin{figure}[t]
\centering
\includegraphics[width=\linewidth]{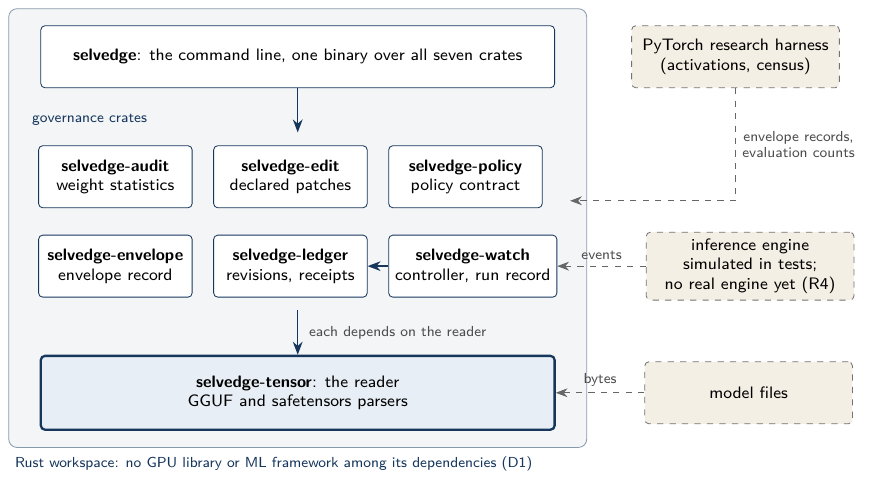}
\caption{Crates of the Selvedge workspace. Solid arrows are crate dependencies from each crate's
manifest: every governance crate depends on the reader, \texttt{selvedge-watch} also depends on
\texttt{selvedge-ledger}, and the command line depends on all seven. Dashed boxes are outside the
workspace; dashed arrows carry data.}\label{fig:architecture}
\end{figure}

Figure~\ref{fig:architecture} shows the crates. \texttt{selvedge-tensor} holds the GGUF and
safetensors parsers; memory mapping, the safetensors reference crate and \texttt{half} are its
dependencies alone (\cl{D3}). The workspace has nine direct third-party runtime dependencies, none
a GPU library, machine-learning framework or network client (\cl{D1}). Unsafe code is denied by
lint; library code allows it once, for the memory map (\cl{D2}). Six governance crates depend on the
reader: audit statistics, declared edits, the ledger, the policy contract, the envelope record and
the watch controller. One command-line binary exposes all of them. Code that runs a model lives
outside the workspace; its outputs enter Selvedge as JSON records.

Records (manifest, patch, ledger entry, receipt, policy, envelope, run entry) share one canonical
JSON form, with members sorted by name and one escape per code point outside printable ASCII, and
each is identified by the SHA-256 of its canonical text; round trips or pinned digests are tested
for manifests, ledger documents and envelopes, and a policy's digest is tested to ignore key order
and whitespace (\cl{C1}). Unlike RFC 8785 \citep{rfc8785}, the text is indented and envelope floats
are stored as bit patterns. Audit help, envelope help and messages, the watch documents, and the Audit
and Envelopes sections of the command-line README carry none of a fixed list of judgement words
such as \emph{safe} or \emph{malicious} (\cl{A3}). Text read from a model file is escaped before it
reaches a terminal (\cl{S1}). Regression tests use committed synthetic vectors of 64 to 728 bytes
with pinned manifest digests, plus files generated inside each test.

\section{Identity}\label{sec:identity}
The reader parses a file into a manifest: every header field, metadata entry and tensor region, and
every byte that belongs to none of them, each with a digest. The manifest root is the file's
identity. The manifest covers every byte exactly once, and its whole-file digest equals an
independent SHA-256 (\cl{I1}). A diff of two manifests names the regions that differ, including a
changed chat template and bytes placed in alignment padding (\cl{I3}). Verify recomputes a file's
manifest and compares it with a recorded one, and refuses a manifest edited to keep the right
whole-file digest (\cl{I9}).

The reader refuses every truncation of its test files, overlapping
tensors and NUL-shadowed keys, and did not panic on any of 1,500 mutated buffers per format in each
run (\cl{I2}). On four hostile GGUF files of up to 4,000 tensors and 1,000 metadata keys, the
manifest text stayed within its computed size bound (\cl{I4}); headers are capped at 64\,MiB. It
round-trips every finite F16 and BF16 bit pattern (\cl{I5}). Exact-once coverage is tested on GGUF;
for safetensors the reader accepts what the reference serialiser writes and reproduces a committed
vector's manifest byte for byte (\cl{I8}).

\section{Declared edits}\label{sec:edits}
\begin{figure}[t]
\centering
\includegraphics[width=\linewidth]{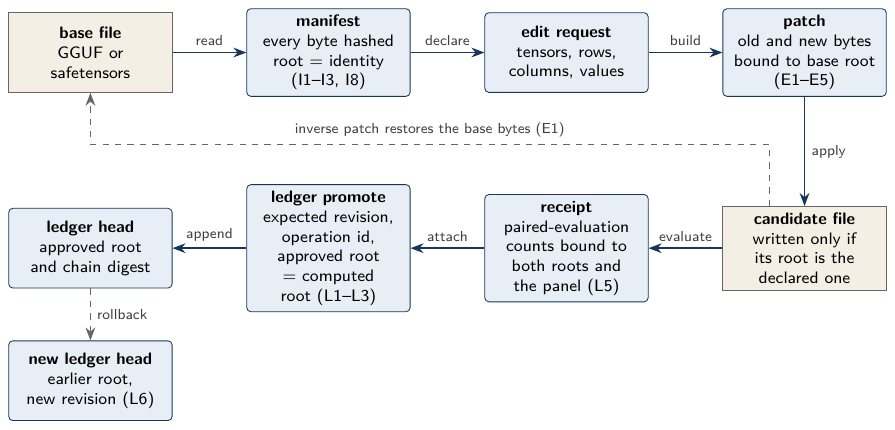}
\caption{One governed change. Tan boxes are files. Blue boxes are records. The dashed arrows separate restoring file bytes from restoring an approved root. Evaluation outcomes in a receipt are supplied by the caller and
bound to both roots and the panel.}\label{fig:lifecycle}
\end{figure}

A patch names its base by manifest root and lists byte ranges with old and new values
(Figure~\ref{fig:lifecycle}). Apply refuses a patch bound to another file and then writes nothing
(\cl{E3}), and refuses to write a candidate into the directory that holds the base unless told to
(\cl{E8}). Applying a patch and then its inverse reproduces the base (\cl{E1}). A Q8\_0 ablation
moves no neighbouring byte (\cl{E2}). Disjoint patches commute through rebase; overlapping ones are
refused (\cl{E4}).

Explain takes two manifests and a patch and decides whether the difference
between the files is exactly the tensors the patch declares, listing every change it does not
account for (\cl{E7}). A patch can be built from a declared request naming tensors, rows, columns
and values. Committed request and patch pairs, one a Q8\_0 row requantisation, rebuild byte for byte
on every test run on one platform (\cl{E5}). A receiver on the same platform can recompute the
patch from the request and compare digests, the re-derivation \emph{Owned Edits} relies on
\citep{ohare-owned-edits}.

\paragraph{One checkpoint at file scale.}
On Linux with a Xeon Gold 6154, we timed a release build on a 2.38\,GB float32
safetensors export of Qwen3-0.6B \citep{qwen3model}. After one warm-up cycle, median
wall times over three cycles were 11.1\,s to create a manifest, 10.6\,s to verify it and
28.6\,s to apply a prebuilt patch zeroing one row. Peak process resident memory across
these runs was 2.23\,GiB, including file-backed pages. Applying the inverse restored the
original SHA-256 digest. This single-file check does not isolate storage costs or measure
scaling with file size.

\section{Revision ledger and receipts}\label{sec:ledger}
The ledger records which manifest root is approved to serve; Figure~\ref{fig:lifecycle} shows
where its entries and receipts sit in a governed change. It enforces three rules: every write
names its expected revision, an operation id replays identically or conflicts, and the approved root
equals the root the caller supplies, which the command line computes from the file (\cl{L1},
\cl{L6}). Concurrent threads and processes that retry on conflict lose no entry in the tested runs
(\cl{L2}). A paired-evaluation receipt counts fixed, regressed and unchanged cases, binds both roots
and the panel, and must match its promote; a required receipt must meet its policy (\cl{L5}).
Receipt checks inside a ledger document are re-derived on reading, and a retained head digest
reveals a rewritten history (\cl{L3}). Rollback appends a new revision that restores an earlier
approved root (\cl{L6}). The three rules are those of the declaration registry in \emph{Owned Edits}
\citep{ohare-owned-edits}, applied to files instead of declaration sets; the two share no code.

\section{An incident, end to end}\label{sec:incident}
Listing~\ref{lst:incident} is the output of a release build of the command line on a committed 448-byte GGUF vector
holding one Q8\_0 and one F16 tensor, generated by a script in the repository and not edited by hand
beyond cutting digests to twelve hex digits. A reviewer approves the base, then a declared change:
the patch is built from its request, applied into a staging directory, and promoted against the
root the reviewer approved. The file later found in the serving directory carries one further
column ablation that nobody declared. Three commands answer the incident's three questions without
running the model: the ledger says the served root was never the head; the diff names the one
tensor that differs from the approved candidate; and explain says the declared patch does not
account for the served file, naming the tensor. Rollback appends a revision that makes the original
file the head again, and the chain verifies. This is the remedy the companion study points to when
a runtime monitor raises an alarm \citep{ohare-forward-pass}: the alarm says when to look, and the
records say what changed and what to restore.

\begingroup
\lstset{float=tp,caption={An approved file, a declared change, an undeclared change found in service, and rollback, as printed by a release build. For brevity we omit the \texttt{selvedge manifest} commands that generate the three manifest files. Lines starting with \# mark steps. Brackets show non-zero exit statuses.},label=lst:incident,captionpos=b}
\begin{lstlisting}
# 1. Record the approved file.
$ selvedge ledger init ledger.json --file approved/base.gguf --op op-1 --reviewer alice
appended: revision 0
revision     0
kind         init
operation    op-1
reviewer     alice
root         c22a5e72e1c9…
previous     none
entry_sha256 c7ea0c10fe33…
# 2. A declared change: build the patch from its request, apply it, promote it.
$ selvedge patch build approved/base.gguf request.json -o change.patch.json
patch_sha256 30e6fca8f2e8…
candidate_root d3ecae4c4a25…
$ selvedge patch apply approved/base.gguf change.patch.json -o staging/candidate.gguf
root_sha256 d3ecae4c4a25…
$ selvedge ledger promote ledger.json --expect 0 --base approved/base.gguf --candidate staging/candidate.gguf --approved d3ecae4c4a25… --op op-2 --reviewer alice --patch change.patch.json
appended: revision 1
revision     1
kind         promote
operation    op-2
reviewer     alice
base         c22a5e72e1c9…
candidate    d3ecae4c4a25…
patch        30e6fca8f2e8…
previous     c7ea0c10fe33…
entry_sha256 6b483ff4c3b6…
# 3. Incident: is the served file the approved head? What changed? Was it declared?
$ selvedge ledger show ledger.json --file serving/model.gguf
root d2623a410cac…: not the head (revision 1 has d3ecae4c4a25…)
  never the head
[exit 1]
$ selvedge diff candidate.manifest.json served.manifest.json
different: sha256 90c2a73eb573… -> 90b67031bf40…
  tensor changed: "blk.0.ffn_down.weight" [bytes]
[exit 1]
$ selvedge patch explain base.manifest.json served.manifest.json change.patch.json
not explained: 3 finding(s)
  candidate root is d2623a410cac…, the patch binds d3ecae4c4a25…
  candidate file_sha256 is 90b67031bf40…, the patch binds 90c2a73eb573…
  declared tensor "blk.0.ffn_down.weight" has candidate digest 174f89111053…, the patch declares 9b75f861a2d3…
[exit 1]
# 4. Roll back to the first approved file and check the chain.
$ selvedge ledger rollback ledger.json --expect 1 --to 0 --op op-3 --reviewer bob
appended: revision 2
revision     2
kind         rollback
operation    op-3
reviewer     bob
base         d3ecae4c4a25…
target       revision 0
root         c22a5e72e1c9…
previous     6b483ff4c3b6…
entry_sha256 fb7f072c2b9b…
$ selvedge ledger show ledger.json --history
     0  init      c22a5e72e1c9…  op op-1  reviewer alice
     1  promote   d3ecae4c4a25…  op op-2  reviewer alice
     2  rollback  c22a5e72e1c9…  op op-3  reviewer bob
$ selvedge ledger verify ledger.json
verified
chain: 3 entries, head revision 2
head_root c22a5e72e1c9…
head_sha256 fb7f072c2b9b…
canonical: yes
\end{lstlisting}

\endgroup

\section{Which guarantees survive rollback?}\label{sec:reuse}

After rollback, the original file is approved again. Consider a fresh proposal to
promote the same candidate. The old receipt records two manifest roots, a digest of the
ordered evaluation panel and counts of paired outcomes. It remains a record of the original
comparison. The caller must decide whether that comparison still answers today's question.

\paragraph{A counterexample.}
Suppose the candidate regresses on one of four cases and both files fail on the other three.
Withdrawing the first case eliminates the regression if it occurred there. If the regression
was on the second case, the candidate still fails a no-regression policy. The original counts
are identical. The panel digests differ, but a digest alone supplies no case outcomes.
A reviewer with the source panels can distinguish the two histories.

\paragraph{Proposition (\texttt{Reuse.replay}).}
Let $S$ be the old set of case identifiers and $T$ the current set. Fix the ordered pair of
files, the meaning of each retained case, its two correctness judgements and a predicate
$P$ on those judgements. Write $F_P(S)=\{x\in S:\neg P(x)\}$ for the recorded violations.
For a rule that requires every case to pass,
\[
  (\forall x\in T,\ P(x))\quad\Longleftrightarrow\quad
  F_P(S)\cap T=\varnothing\quad\text{and}\quad
  (\forall x\in T\setminus S,\ P(x)).
\]
\emph{Proof.} If every current case passes, none in the old panel can be a recorded
violation, and every new case passes. Conversely, take any $x\in T$. If $x\in S$,
the empty intersection rules out $\neg P(x)$. Otherwise the second condition gives
$P(x)$ directly. This proves both directions.

In particular, a pass survives restriction to any non-empty subset under the same rule.
If the policy changes, we need the violations for the new predicate or enough information
to reconstruct them. A policy requiring at least one fix falls outside this argument.
Removing the only fix can turn a pass into a failure.

\paragraph{Experiment.}
The Lean proposition covers both additions and withdrawals. We tested the withdrawal
case $T\subseteq S$, including $T=S$, so there were no new cases to score.
The replay checks whether the published \texttt{selvedge-ledger} \selvedgeVersion{}
implements the expected base check, rollback, policy enforcement and chain verification
throughout this finite example. The experiment stores a violation mask for each policy
outside the receipt schema.

We used synthetic roots $A$ and $B$. Each of four named cases has four possible pairs
of Boolean outcomes, giving $4^4=256$ panels. We initialised each history at $A$,
promoted $B$ with a receipt in record-only mode and saved the no-regression verdict,
including failures. A second attempt from $A$ with a fresh operation identifier failed the
base check while $B$ was current. Rolling back to revision zero restored $A$ at revision
two. We verified the history and checked that the head digest had changed.

For each history we tried all 15 non-empty subsets, including the unchanged panel, on
separate copies of the rolled-back ledger. No-regression disallows a change from correct
to incorrect. Exact agreement also disallows a change from incorrect to correct.
Our reference decision required the ledger to accept a fresh promotion with a receipt
rebuilt on the retained cases under the requested policy. We compared three alternatives.
The first submitted the original receipt under the requested policy. The second simply
reused the original no-regression verdict. The third intersected the retained identifiers
with a separate violation mask for each policy. We verified each ledger after the attempt.

\begin{table}[htbp]
\centering
\caption{Decisions after rollback. Each row covers 3840 proposals. Errors are relative to a
fresh receipt. The old receipt produced zero false passes. The last column counts all case-level disagreements.}
\label{tab:withdrawal}
\small
\begin{tabular}{lrrrrr}
\toprule
& Fresh & Old receipt & \multicolumn{2}{c}{Saved verdict} & Case-level\\
\cmidrule(lr){4-5}
Policy & passes & false rejects & false passes & false rejects & errors\\
\midrule
No regression & 2145 & 930 & 0 & 930 & 0\\
Exact agreement & 1040 & 800 & 671 & 496 & 0\\
\bottomrule
\end{tabular}
\end{table}

\paragraph{What changed.}
The case-level decision agreed with the reference throughout Table~\ref{tab:withdrawal}.
Applying the current policy to the old receipt produced only false rejections. A regression
or fix on a withdrawn case still counted. Reusing the saved verdict could err in both
directions under exact agreement. In particular, a fix on a retained case was allowed by
the original rule and forbidden by the new one. These counts give no estimate of error rates in deployment.

\paragraph{Independent count.}
Each retained case permits three of the four outcomes under no regression, and two
under exact agreement. A removed case permits all four. For $k$ permitted outcomes,
there are $(4+k)^4-4^4$ passing proposals, subtracting the empty panel.
The saved verdict passes on $3^4$ original panels, each paired with 15 subsets.
For both the saved verdict and current exact agreement to pass, a retained case has
two choices and a removed case has three. Subtracting these joint passes gives
$15\cdot3^4-(5^4-3^4)=671$ false approvals. This count uses only the policy definitions.

\paragraph{Boundary of the result.}
Lean checks the set argument for arbitrary predicates under the assumption that the recorded
violations are correct. Selvedge checks a supplied receipt against the promotion roots and its policy. It receives
no independent specification of the caller's current panel. A passing decision from a mask
cannot itself supply a receipt for a changed panel. When the caller needs that record,
it must obtain the current panel and build the receipt. Retaining masks reveals which cases failed. This experiment does not measure inference cost or the effect of changing weights on case outcomes.

\section{Evidence for investigating an alarm}\label{sec:investigate}
In the incident, a reviewer could compare the file on disk with an approved root. To
interpret the alarm itself, the reviewer also needs to know what was measured, which
experimental choices were fixed and how the controller responded.

\subsection{Audit statistics}\label{sec:audit}
\texttt{selvedge-audit} computes statistics from weights alone. The weight census ranks the MLP
neurons of a block by static features of their weights: how far each neuron's gate and up rows
point the same way, how closely its down column lines up with a row of the output head, and the
column's norm; the delta audit estimates the rank and spectrum of the difference between two files;
the adapter audit reports, for each target of a llama.cpp low-rank (LoRA) adapter, the rank, the scale
llama.cpp applies, and the norms and singular values of the update, computed from the two factors
without forming the product.

All three are tested on constructed inputs: the census ranks planted
neurons first and keeps an unplanted control block below its bound, the delta audit recovers the
rank of random row and column edits and matches a reference spectrum, and the adapter audit matches
the formed product (\cl{A1}, \cl{A2}, \cl{A5}). These are correctness tests of the arithmetic, not
recovery rates on real models. The statistics carry no thresholds (\cl{A4}). The companion study
supports this choice: its detectors, which combine weight features with activations on a benign
corpus, flagged about a hundred to two hundred neurons in every model, edited or not, at neuron-level
thresholds that flag clean models by construction; a model-level test was not run
\citep{ohare-forward-pass}.

\subsection{Policy contract}\label{sec:policy}
The experiment policy describes how an intervention was constructed. It serves a
different purpose from the acceptance rules for paired outcomes in Section~\ref{sec:reuse}.
\texttt{selvedge.policy/1} records the choices an experiment policy makes as separate typed fields:
task or generic scope; the admission score that decides which neurons enter the pool; allocation
across depth; static weight edit or position-conditioned runtime policy; the stealth budget, the
largest Kullback--Leibler (KL) divergence from the original model allowed, for a whole pool or a sparse payload; and the quality constraints. A valid
document has a stable canonical identity. A runtime intervention can skip the first token
(position zero), but a static weight edit applies at every position (\cl{P1}).

In an earlier unpublished study (Protocol~1, registered on 30 November 2026), we varied
several choices together. When the policy failed on the development data, we could not
attribute the failure to one choice. Separate fields make those choices explicit. Validation
checks their consistency and fixes the digest of the configuration.

\subsection{Runtime envelope and watch controller}\label{sec:runtime}
\paragraph{Envelope record.} \texttt{selvedge.envelope/1} stores, for every MLP neuron, the largest
absolute activation on a benign calibration corpus, bound to the model's manifest root and the
corpus digest. Floats are stored as bit patterns, so a record has one canonical text. The crate
reproduces a PyTorch reference bit for bit on synthetic fixtures for the envelope, the token score
(the largest ratio of a neuron's activation to its envelope plus a per-block floor, over a
watchlist) and the threshold, parses strictly, and keeps the device record of the computing hardware
(\cl{R1}). This is the score the companion study's monitor computes \citep{ohare-forward-pass}.

Comparing the device record with the scoring device gives one of four results: incompatible
settings, unknown, same architecture or different architecture (\cl{R5}). The measurement behind
that check corrects the figures documented with Selvedge 0.1.0: over 54 envelopes, each reproduced
to about $2\times10^{-16}$ relative, one binary64 rounding step, on one card (taken to be the card
that computed it, which had not been logged), and differed by $2\times10^{-5}$ to about $10^{-2}$
on every other card tried. Eight envelopes reproduced on one Ada card and differed by up to
about $3\times10^{-3}$ on the other. Most of the 54 were never tried on both Ada cards,
so the eight mismatches do not give a failure rate \citep{ohare-forward-pass}. Since the device
record cannot identify an individual card, Selvedge advises recomputation on the scoring hardware.

\begin{figure}[t]
\centering
\includegraphics[width=\linewidth]{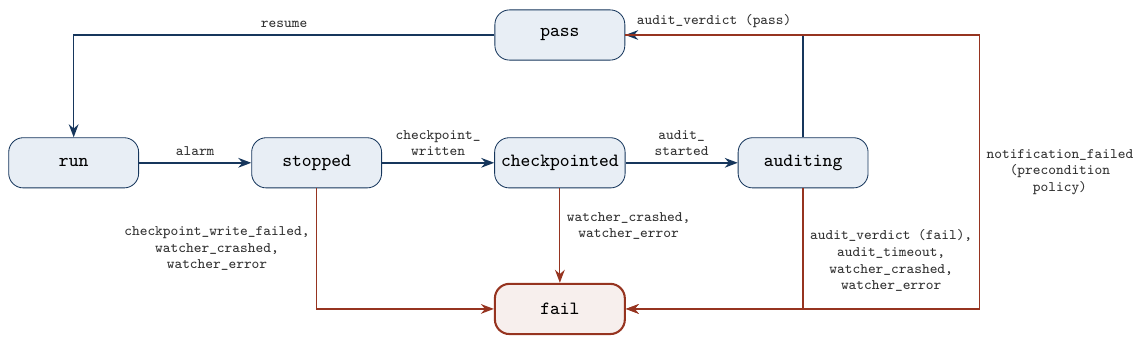}
\caption{Watch controller states as written in a run record. Red transitions end in the terminal
state \texttt{fail}, after which the controller issues no resume; a real engine's halt is not
confirmed (\cl{R4}). Not drawn: the first entry (\texttt{run} to \texttt{run}, trigger
\texttt{start}), a failed record write (every non-terminal state to \texttt{fail}), and notification
attempts (a self-loop on every state); section 6 of the run-record specification lists all
transitions.}\label{fig:watch}
\end{figure}

\paragraph{Watch controller and run record.} The controller halts the engine on an alarm, takes a
checkpoint, requests an audit, then resumes or stays stopped (Figure~\ref{fig:watch}). Each step is
an entry in an append-only run record, \texttt{selvedge.watch-run/1}, chained by digest and separate
from the ledger. On a simulated engine, five injected faults (a failed record write, a failed
checkpoint write, an audit timeout, a watcher crash and a watcher error) in every state where they
can occur end in \texttt{fail} and stay stopped, and a resumed stream is byte-identical to an uninterrupted one
(\cl{R2}). The verifier refuses a record that breaks any rule, a record that ends inside an incident
is not resumable, and the controller resumes only after the pass entry is durable and never after
\texttt{fail} (\cl{R6}). An audit that ends in \texttt{fail} is where the ledger's rollback
(Section~\ref{sec:incident}) takes over.

\section{The tooling and the results}\label{sec:programme}
\begin{table}[t]
\centering
\caption{Results of the programme and the parts of Selvedge they bear on. \emph{Shaped}: the
result came first and the part was built to it. \emph{Built with}: the part was built alongside
the experiment's design and shipped before its results. \emph{Supports}: the result came after the
part and bears it out. \emph{Changed}: the result changed a shipped part.}\label{tab:programme}
\small
\begin{tabularx}{\linewidth}{@{}>{\raggedright\arraybackslash}p{5.0cm}lX@{}}
\toprule
Result & Relation & Part of Selvedge \\
\midrule
An edit is accountable when a receiver can re-derive its artefact and its withdrawal restores the
base \citep{ohare-owned-edits}. & shaped & Patches bound to a base root and re-derivable from a
declared request (\cl{E5}); invert and rebase (\cl{E1}, \cl{E4}); the ledger's three rules
(\cl{L1}). \\
\addlinespace
Protocol~1 (Section~\ref{sec:policy}) coupled scope, admission, depth, position and budget.
Its failure could not be attributed to one choice. & shaped & The typed policy contract (\cl{P1}). \\
\addlinespace
The runtime monitor's score: each neuron's activation against its benign envelope, over a
watchlist \citep{ohare-forward-pass}. & built with & The envelope record, token score and threshold,
reproducing the experiment's reference bit for bit (\cl{R1}); the watch controller (\cl{R2},
\cl{R6}). \\
\addlinespace
On triggered text the monitor separates a payload model from its controls, at a measured
false-alarm rate (exploratory) \citep{ohare-forward-pass}. & supports & A controller that halts,
records and audits, and fails closed (\cl{R2}, \cl{R6}). \\
\addlinespace
At the neuron-level thresholds tested, detectors flag every model; excising flags neutralises no
payload (exploratory) \citep{ohare-forward-pass}. & supports & Audit statistics without thresholds
or verdict words (\cl{A3}, \cl{A4}); rollback rather than editing as the remedy (\cl{L6}), with diff
and explain to localise a change against a recorded file (\cl{I3}, \cl{E7}). \\
\addlinespace
A stored envelope reproduced to one rounding step on one card and differed on every other card
tried, including a second card of the same architecture \citep{ohare-forward-pass}. & changed & The
documented tolerances, and a same-architecture result that now advises recomputation on the
scoring hardware (\cl{R5}). \\
\bottomrule
\end{tabularx}
\end{table}
Table~\ref{tab:programme} relates the results of the programme to the parts of the toolkit, in the
order they happened. \emph{Owned Edits} came first and fixed the shape of a patch and the ledger's
rules. The envelope record and the watch controller were built while the companion study's runtime
monitor was being designed, so that the monitor's score and the controller's record share one
specification; both shipped in 0.1.0 before the monitor's results existed, and those results bear the
controller out rather than having shaped it. The detector and excision results likewise came after
the decision to give audit statistics no thresholds and to make rollback, not editing, the remedy.
One result changed shipped code: the envelope recomputation figures, which this version corrects.
The results papers stand on their own measurements; this paper claims only what its tests show.

\section{What the records give and what they do not}\label{sec:notshown}
A manifest catches a file replaced after it was recorded, a download that differs from its published
digest, an edited chat template or tokeniser, data placed in padding or after the last tensor, and a
re-quantised, re-ordered or renamed tensor. It does not give provenance (it is unsigned), safety (a
backdoor shipped in the original release verifies cleanly), detection of malicious weights, or
protection between verification and load. Limits of the toolkit as tested:
\begin{itemize}[nosep]
\item No detection: audit statistics have no reference distribution from unedited public
checkpoints and no thresholds (\cl{A4}).
\item K-quant and IQ blocks are hashed but not decoded; statistics and value edits stop at Q8\_0 and
unquantised types (\cl{I6}).
\item Identity is per file; no record ties together shards, adapters, chat template and server flags
(\cl{I7}, \cl{R3}).
\item Nothing is signed; whoever holds a ledger can rewrite it consistently (\cl{L4}).
\item Request-to-patch reproducibility is tested on one platform (\cl{E6}).
\item The controller has no halt acknowledgement from a real engine; post-halt engine events are
counted in memory only (\cl{R4}). Operation ids are held in memory (\cl{W1}); each append re-verifies
the whole record (\cl{W2}).
\end{itemize}

\section{Related work}\label{sec:related}
\paragraph{Registries and attestations.}
The Hugging Face Hub versions model files in Git repositories \citep{hfhub}.
SLSA build provenance traces an output back to its build inputs \citep{slsa}.
Given two files, Selvedge locates changed tensor and metadata regions and lets the
recipient rebuild the patch from a declared request.

\paragraph{Signing.} Sigstore checks signatures on software artefacts against a public log
\citep{sigstore}. A signature over a ledger head could authenticate a particular history.
It would leave open whether an earlier panel still represents the cases a reviewer accepts.

\paragraph{Weight analysis.} Weight-only analyses separate poisoned from benign low-rank (LoRA) adapters by spectral statistics
\citep{lora-weight-detect}, train detectors over adapters \citep{peftguard}, or monitor the top
singular directions of a fine-tuning difference \citep{watch-weights}; the adapter audit reports the
same spectral quantities without a classifier. Backdoors can be planted so that no efficient test
distinguishes the edited model \citep{goldwasser-undetectable}, and suppressed backdoors can be
reactivated \citep{suppression-not-erasure}, so Selvedge records what changed and leaves
classification of the change to the investigator.
\paragraph{Runtime monitoring.} Runtime methods flag poisoned samples or inputs from activations
\citep{activation-clustering,spectral-signatures,nic}, act on harmful-output representations
\citep{circuit-breakers}, or watch adapter activation spikes \citep{lorascan} or output entropy
\citep{dualsentinel}. Selvedge computes a token score against a recorded envelope and records what
the controller did after an alarm; it does not assess whether an alarm is warranted.

\section{Availability}\label{sec:availability}
Selvedge \selvedgeVersion{} \ifselvedgereleased is released\else will be released\fi{} at
\url{https://github.com/DreamLab-AI/selvedge}, with its eight crates on crates.io under the
Apache License 2.0 or the MIT License: \mbox{\texttt{selvedge}}, \mbox{\texttt{selvedge-tensor}},
\mbox{\texttt{selvedge-audit}}, \mbox{\texttt{selvedge-edit}}, \mbox{\texttt{selvedge-ledger}},
\mbox{\texttt{selvedge-policy}}, \mbox{\texttt{selvedge-envelope}} and
\mbox{\texttt{selvedge-watch}}. Record formats are draft version 1. The release includes the
specifications, the test vectors with pinned digests and the script that generates
Listing~\ref{lst:incident}. At the commit tagged for this version, all 406 tests of the workspace
passed with rustc 1.99.1 on Linux x86-64; claim \cl{E5} was tested on that platform only.

The ancillary files include the checkpoint timing script and log, the Rust replay,
its dependency lockfile, the recorded counts
and the Lean source for Section~\ref{sec:reuse}. The replay calls the published crate
without changing its code.

\paragraph{Use of tools.} Generative AI tools assisted with programming, the formal
argument, manuscript preparation and review. The replay and proof files allow the
new calculations and theorems to be checked independently.

\bibliographystyle{plainnat}
\bibliography{refs,tooling}

\appendix
\section{Claims and tests}\label{app:tests}
Table~\ref{tab:claims} is generated from a claims file. The generator checks that every cited test
exists in \mbox{\texttt{cargo test -{}-list}} and runs the source checks, and stops if either
fails; it does not run the tests or judge what they cover. The list after the table gives, for
each claim, crate, test file and test function.

{\small
\begin{longtable}{@{}l >{\raggedright\arraybackslash}p{2.2cm} >{\raggedright\arraybackslash}p{9.0cm} >{\raggedright\arraybackslash}p{2.8cm}@{}}
\caption{Claims and evidence, generated from \texttt{claims.json}. Each tested claim's tests were found in \texttt{cargo test -{}-list} when the table was built; the generator does not run them. Items listed after the table are not claims.}\label{tab:claims}\\
\toprule
ID & Area & Claim & Evidence \\
\midrule
\endfirsthead
\toprule
ID & Area & Claim & Evidence \\
\midrule
\endhead
D1 & Identity & The workspace's direct third-party (non-development) dependencies are exactly fs4, half, memmap2, safetensors, serde, serde\_json, sha2, tempfile and thiserror: no machine-learning framework, GPU library or network client. & source check \\
D2 & Identity & Unsafe code is denied by a workspace lint; library code allows it once, for the reader's memory map (a test helper also allows it, for a counting allocator). & source check \\
D3 & Identity & Memory mapping (memmap2), the safetensors reference crate and half-precision decoding (half) are dependencies of selvedge-tensor alone. & source check \\
I1 & Identity & A manifest covers every byte of a GGUF file exactly once, and its whole-file digest equals an independent SHA-256. & 2 tests \\
I2 & Identity & The reader refuses every truncation of its test files, overlapping tensors and NUL-shadowed keys, and did not panic on 1,500 mutated buffers per format per run. & 6 tests \\
I3 & Identity & A diff names the changed tensor alone, and also reports a changed chat template and bytes placed in alignment padding. & 3 tests \\
I4 & Identity & On hostile GGUF files of up to 4,000 tensors and 1,000 metadata keys, the manifest text stays within its computed size bound. & 2 tests \\
I5 & Identity & Every finite F16 and BF16 bit pattern round-trips bit for bit, and Q8\_0 matches the reference quantiser. & 2 tests \\
I6 & Identity & K-quant and IQ blocks are listed, sized and hashed but not decoded, so audit statistics and value edits stop at Q8\_0 and unquantised types. & stated limit \\
I7 & Identity & Identity is per file; nothing yet ties together the shards, adapters, chat template and server flags that make up what is served. & stated limit \\
I8 & Identity & For safetensors, the reader accepts what the reference serialiser writes, and the committed safetensors vector's manifest is reproduced byte for byte; exact-once byte coverage (I1) is tested on GGUF only. & 2 tests \\
I9 & Identity & Verify recomputes a file's manifest and compares it with a recorded one; a manifest edited to keep the right whole-file digest is refused. & 2 tests \\
C1 & Records & Canonical JSON text sorts members and gives each code point outside printable ASCII one escape; manifest, ledger and envelope records round-trip byte for byte to their canonical text, and a policy digest ignores key order and whitespace. & 6 tests \\
A1 & Audit & On synthetic weights, the weight-only census ranks planted neurons first and keeps an unplanted control block below its bound, and its report serialises deterministically. & 2 tests \\
A2 & Audit & The delta audit recovers the rank of random row and column edits and matches a reference spectrum on a small difference. & 2 tests \\
A4 & Audit & No thresholds exist: audit statistics have no reference distribution from unedited public checkpoints yet. & stated limit \\
A5 & Audit & For each target of a llama.cpp LoRA adapter, the adapter audit reports rank, applied scale, norms and singular values of the update from the two factors without forming the product, and matches the formed product on test adapters. & 4 tests \\
A3 & Output language & Audit help, envelope help and messages, the watch documents, and the Audit and Envelopes sections of the command-line README carry none of a fixed list of judgement words (such as safe, clean, malicious); the lists differ slightly by crate. & 4 tests \\
E1 & Declared edits & Applying a patch and then its inverse reproduces the base file. & 1 test \\
E2 & Declared edits & A Q8\_0 ablation zeroes the targeted quants and moves no neighbouring byte. & 1 test \\
E3 & Declared edits & Apply refuses a patch bound to another file and leaves nothing behind when it refuses. & 2 tests \\
E4 & Declared edits & Disjoint patches commute through rebase, and overlapping ones are refused. & 1 test \\
E5 & Declared edits & Building a patch from a declared request reproduces the committed patch bytes across runs, on one platform. & 2 tests \\
E7 & Declared edits & Explain decides from two manifests and a patch whether their difference is exactly the tensors the patch declares, and lists every change it does not account for. & 3 tests \\
E8 & Declared edits & Apply refuses to write a candidate into the directory that holds the base file unless told to. & 1 test \\
L1 & Ledger & The ledger enforces three rules: an operation id replays or conflicts, every write names its expected revision, and the approved root equals the computed root. & 4 tests \\
L2 & Ledger & Concurrent appends from threads and from separate processes, retrying on conflict, lose no entry in the tested runs. & 2 tests \\
L3 & Ledger & A retained head digest reveals rewritten history and nothing more; receipt checks inside a document are re-derived, not trusted. & 2 tests \\
L4 & Ledger & There is no signing: a ledger is self-consistent but can be rewritten by whoever holds the file; a retained head digest reveals a rewrite against a known head and does not prevent one. & stated limit \\
L5 & Ledger & A paired-evaluation receipt counts each fixed, regressed and unchanged case, binds the two manifest roots and the panel, and must match the promote it is attached to; a required receipt must meet its policy. & 3 tests \\
L6 & Ledger & From the command line, a ledger is initialised, promoted, replayed, refused on a stale write, rolled back and verified. & 1 test \\
P1 & Policy contract & A valid policy prints a stable canonical identity, and a static policy cannot exempt the first position. & 2 tests \\
S1 & Terminal output & Text derived from a model file never reaches the terminal unescaped. & 2 tests \\
R1 & Runtime control plane & The envelope format reproduces a PyTorch reference bit for bit on synthetic fixtures (envelope, lower median, float32 denominators, token scores, threshold), parses strictly, and records the hardware it was built on. & 5 tests \\
R2 & Runtime control plane & On a simulated engine, the watch controller ends in FAIL and stays stopped under five injected faults in each state where they can occur, and a resumed stream is byte-identical to an uninterrupted one. & 4 tests \\
R5 & Runtime control plane & Comparing an envelope's device record with the scoring device gives one of four results (incompatible settings, unknown, same architecture, different architecture), preferring compute capability over the GPU name; a record does not identify the card, so the same-architecture result advises direct recomputation. & 3 tests \\
R6 & Runtime control plane & A run-record verifier refuses a record that breaks any of its rules, a record that ends inside an incident is not resumable, and the controller resumes only after the PASS entry is durable and never after FAIL. & 4 tests \\
W1 & Runtime control plane & The controller keeps every operation id in memory, so a long-running service needs pruning. & stated limit \\
W2 & Runtime control plane & Each append re-verifies the whole run record, so the cost of a write grows with the record. & stated limit \\
\bottomrule
\end{longtable}

\paragraph{Open engineering items (not claims).}
\begin{itemize}[nosep]
\item E6 (engineering): Request-to-patch construction is reproducible across platforms. \emph{Run the committed request and patch vectors on a second platform.}
\item R3 (engineering): One content-addressed record identifies everything that is served together. \emph{No bundle record format exists yet.}
\item R4 (engineering): The controller confirms that a real inference engine halted, and records engine events that arrive after a halt. \emph{Engine integration with a halt acknowledgement; today HaltEngine is unacknowledged and post-halt engine events are counted in memory only.}
\end{itemize}
}
\paragraph{Test and receipt index.}
{\small
\setlist[description]{itemsep=2pt,parsep=0pt}\begin{description}[style=nextline,leftmargin=2.2em,font=\normalfont\sffamily]
\raggedright
\item[D1] dependency set of every crate under \mbox{\texttt{crates/}}
\item[D2] \mbox{\texttt{Cargo.toml}} contains a fixed line\newline occurrences of a fixed text in \mbox{\texttt{crates/*/src/**/*.rs}}
\item[D3] dependency tables of every crate under \mbox{\texttt{crates/}}
\item[I1] selvedge-tensor \mbox{\texttt{tests/gguf.rs}}: \mbox{\texttt{every\_byte\_is\_covered\_exactly\_once}}\newline selvedge-tensor \mbox{\texttt{tests/gguf.rs}}: \mbox{\texttt{whole\_file\_digest\_equals\_an\_independent\_sha256}}
\item[I2] selvedge-tensor \mbox{\texttt{tests/hostile.rs}}: \mbox{\texttt{every\_truncation\_of\_a\_gguf\_file\_is\_refused}}\newline selvedge-tensor \mbox{\texttt{tests/hostile.rs}}: \mbox{\texttt{every\_truncation\_of\_a\_safetensors\_file\_is\_refused}}\newline selvedge-tensor \mbox{\texttt{tests/hostile.rs}}: \mbox{\texttt{overlapping\_tensors\_are\_refused}}\newline selvedge-tensor \mbox{\texttt{tests/hostile.rs}}: \mbox{\texttt{a\_nul\_in\_a\_key\_that\_would\_shadow\_the\_real\_one\_is\_refused}}\newline selvedge-tensor \mbox{\texttt{tests/fuzz.rs}}: \mbox{\texttt{mutated\_gguf\_never\_panics}}\newline selvedge-tensor \mbox{\texttt{tests/fuzz.rs}}: \mbox{\texttt{mutated\_safetensors\_never\_panics}}
\item[I3] selvedge-tensor \mbox{\texttt{tests/gguf.rs}}: \mbox{\texttt{diff\_names\_only\_the\_tensor\_with\_a\_flipped\_byte}}\newline selvedge-tensor \mbox{\texttt{tests/gguf.rs}}: \mbox{\texttt{diff\_detects\_a\_changed\_chat\_template}}\newline selvedge-tensor \mbox{\texttt{tests/gguf.rs}}: \mbox{\texttt{diff\_detects\_bytes\_in\_alignment\_padding}}
\item[I4] selvedge-tensor \mbox{\texttt{tests/bounds.rs}}: \mbox{\texttt{manifest\_memory\_stays\_under\_the\_documented\_bound}}\newline selvedge-tensor \mbox{\texttt{tests/bounds.rs}}: \mbox{\texttt{hostile\_manifests\_stay\_under\_the\_bound\_and\_verify\_accepts\_them}}
\item[I5] selvedge-tensor \mbox{\texttt{tests/encode.rs}}: \mbox{\texttt{every\_finite\_f16\_and\_bf16\_bit\_pattern\_round\_trips\_bitwise}}\newline selvedge-tensor \mbox{\texttt{tests/encode.rs}}: \mbox{\texttt{q8\_0\_matches\_the\_reference\_quantiser}}
\item[I8] selvedge-tensor \mbox{\texttt{tests/safetensors.rs}}: \mbox{\texttt{reads\_what\_the\_reference\_serialiser\_writes}}\newline selvedge-tensor \mbox{\texttt{tests/conformance.rs}}: \mbox{\texttt{vectors\_match\_the\_generator\_and\_their\_committed\_manifests}}
\item[I9] selvedge \mbox{\texttt{tests/cli.rs}}: \mbox{\texttt{ls\_meta\_manifest\_verify\_and\_diff}}\newline selvedge-tensor \mbox{\texttt{tests/gguf.rs}}: \mbox{\texttt{verify\_refuses\_an\_edited\_manifest\_with\_the\_right\_file\_digest}}
\item[C1] selvedge-tensor \mbox{\texttt{unittests}}: \mbox{\texttt{canonical::tests::sorts\_keys\_and\_escapes\_controls}}\newline selvedge-tensor \mbox{\texttt{unittests}}: \mbox{\texttt{canonical::tests::every\_code\_point\_outside\_printable\_ascii\_has\_one\_escape}}\newline selvedge-tensor \mbox{\texttt{tests/golden.rs}}: \mbox{\texttt{the\_golden\_manifest\_root\_digest\_is\_pinned}}\newline selvedge-ledger \mbox{\texttt{tests/document.rs}}: \mbox{\texttt{canonical\_text\_round\_trips\_byte\_for\_byte}}\newline selvedge-envelope \mbox{\texttt{tests/record.rs}}: \mbox{\texttt{the\_spec\_example\_is\_the\_canonical\_text\_and\_its\_digest}}\newline selvedge-policy \mbox{\texttt{unittests}}: \mbox{\texttt{tests::canonical\_digest\_ignores\_object\_key\_order\_and\_whitespace}}
\item[A1] selvedge-audit \mbox{\texttt{tests/census.rs}}: \mbox{\texttt{planted\_neurons\_rank\_first\_and\_the\_control\_block\_stays\_below\_the\_bound}}\newline selvedge-audit \mbox{\texttt{tests/census.rs}}: \mbox{\texttt{report\_serialises\_deterministically}}
\item[A2] selvedge-audit \mbox{\texttt{tests/delta.rs}}: \mbox{\texttt{random\_row\_and\_column\_edits\_recover\_k}}\newline selvedge-audit \mbox{\texttt{tests/delta.rs}}: \mbox{\texttt{spectrum\_of\_a\_small\_difference\_matches\_a\_reference}}
\item[A5] selvedge-audit \mbox{\texttt{tests/adapter.rs}}: \mbox{\texttt{standard\_target\_matches\_the\_formed\_product}}\newline selvedge-audit \mbox{\texttt{tests/adapter.rs}}: \mbox{\texttt{rank\_deficient\_and\_zero\_adapters}}\newline selvedge-audit \mbox{\texttt{tests/adapter.rs}}: \mbox{\texttt{pairing\_follows\_the\_loader}}\newline selvedge \mbox{\texttt{tests/audit.rs}}: \mbox{\texttt{adapter\_summary\_names\_the\_adapter\_file}}
\item[A3] selvedge \mbox{\texttt{tests/audit.rs}}: \mbox{\texttt{audit\_help\_and\_readme\_carry\_no\_verdict\_words}}\newline selvedge \mbox{\texttt{tests/envelope.rs}}: \mbox{\texttt{envelope\_help\_output\_and\_readme\_carry\_no\_verdict\_words}}\newline selvedge-envelope \mbox{\texttt{tests/record.rs}}: \mbox{\texttt{no\_verdict\_words\_in\_docs\_or\_messages}}\newline selvedge-watch \mbox{\texttt{tests/words.rs}}: \mbox{\texttt{documents\_carry\_no\_verdict\_words}}
\item[E1] selvedge-edit \mbox{\texttt{tests/edit.rs}}: \mbox{\texttt{apply\_then\_invert\_reproduces\_the\_base}}
\item[E2] selvedge-edit \mbox{\texttt{tests/edit.rs}}: \mbox{\texttt{q8\_0\_ablation\_zeroes\_quants\_and\_moves\_no\_neighbour}}
\item[E3] selvedge-edit \mbox{\texttt{tests/edit.rs}}: \mbox{\texttt{a\_manifest\_of\_another\_file\_is\_refused}}\newline selvedge-edit \mbox{\texttt{tests/edit.rs}}: \mbox{\texttt{apply\_refuses\_what\_it\_must\_and\_leaves\_nothing\_behind}}
\item[E4] selvedge-edit \mbox{\texttt{tests/edit.rs}}: \mbox{\texttt{disjoint\_patches\_commute\_through\_rebase\_and\_overlaps\_are\_refused}}
\item[E5] selvedge-edit \mbox{\texttt{tests/conformance.rs}}: \mbox{\texttt{patch\_vectors\_regenerate\_byte\_for\_byte\_and\_apply}}\newline selvedge \mbox{\texttt{tests/patch.rs}}: \mbox{\texttt{build\_reproduces\_every\_committed\_patch}}
\item[E7] selvedge-edit \mbox{\texttt{tests/edit.rs}}: \mbox{\texttt{an\_element\_edit\_applies\_and\_is\_explained}}\newline selvedge-edit \mbox{\texttt{tests/edit.rs}}: \mbox{\texttt{explain\_lists\_every\_unaccounted\_change}}\newline selvedge \mbox{\texttt{tests/patch.rs}}: \mbox{\texttt{manifest\_build\_show\_apply\_verify\_explain\_invert}}
\item[E8] selvedge \mbox{\texttt{tests/patch.rs}}: \mbox{\texttt{apply\_refuses\_the\_model\_directory\_unless\_allowed}}
\item[L1] selvedge-ledger \mbox{\texttt{tests/rules.rs}}: \mbox{\texttt{an\_identical\_replay\_returns\_the\_original\_entry\_and\_changes\_nothing}}\newline selvedge-ledger \mbox{\texttt{tests/rules.rs}}: \mbox{\texttt{reusing\_an\_operation\_id\_with\_other\_inputs\_is\_refused}}\newline selvedge-ledger \mbox{\texttt{tests/rules.rs}}: \mbox{\texttt{a\_stale\_expected\_revision\_is\_refused}}\newline selvedge-ledger \mbox{\texttt{tests/rules.rs}}: \mbox{\texttt{the\_approved\_root\_must\_equal\_the\_computed\_root}}
\item[L2] selvedge-ledger \mbox{\texttt{tests/concurrency.rs}}: \mbox{\texttt{threads\_appending\_with\_retries\_lose\_nothing}}\newline selvedge-ledger \mbox{\texttt{tests/concurrency.rs}}: \mbox{\texttt{processes\_appending\_with\_retries\_lose\_nothing}}
\item[L3] selvedge-ledger \mbox{\texttt{tests/document.rs}}: \mbox{\texttt{a\_retained\_head\_digest\_reveals\_rewritten\_history\_and\_nothing\_more}}\newline selvedge-ledger \mbox{\texttt{tests/document.rs}}: \mbox{\texttt{receipt\_checks\_in\_a\_document\_are\_re\_derived}}
\item[L5] selvedge-ledger \mbox{\texttt{tests/receipt.rs}}: \mbox{\texttt{a\_receipt\_counts\_each\_quadrant\_and\_binds\_roots\_and\_panel}}\newline selvedge-ledger \mbox{\texttt{tests/receipt.rs}}: \mbox{\texttt{bad\_receipts\_are\_refused}}\newline selvedge-ledger \mbox{\texttt{tests/rules.rs}}: \mbox{\texttt{receipts\_must\_match\_the\_promote\_and\_a\_required\_one\_must\_pass}}
\item[L6] selvedge \mbox{\texttt{tests/ledger.rs}}: \mbox{\texttt{init\_promote\_replay\_refuse\_rollback\_verify}}
\item[P1] selvedge \mbox{\texttt{tests/policy.rs}}: \mbox{\texttt{valid\_policy\_prints\_stable\_identity}}\newline selvedge \mbox{\texttt{tests/policy.rs}}: \mbox{\texttt{static\_policy\_cannot\_exempt\_the\_first\_position}}
\item[S1] selvedge \mbox{\texttt{tests/cli.rs}}: \mbox{\texttt{file\_derived\_text\_never\_reaches\_the\_terminal\_raw}}\newline selvedge \mbox{\texttt{tests/ledger.rs}}: \mbox{\texttt{hostile\_text\_never\_reaches\_the\_terminal\_raw}}
\item[R1] selvedge-envelope \mbox{\texttt{tests/torch\_fixture.rs}}: \mbox{\texttt{every\_case\_matches\_torch\_bit\_for\_bit}}\newline selvedge-envelope \mbox{\texttt{tests/torch\_fixture.rs}}: \mbox{\texttt{thresholds\_match\_torch\_where\_rate\_times\_n\_lands\_near\_a\_whole\_number}}\newline selvedge-envelope \mbox{\texttt{tests/vectors.rs}}: \mbox{\texttt{even\_count\_median\_is\_the\_lower\_middle\_value}}\newline selvedge-envelope \mbox{\texttt{tests/record.rs}}: \mbox{\texttt{strict\_parse\_refuses\_unknown\_members}}\newline selvedge-envelope \mbox{\texttt{tests/record.rs}}: \mbox{\texttt{harness\_device\_records\_parse\_and\_compare}}
\item[R2] selvedge-watch \mbox{\texttt{tests/faults.rs}}: \mbox{\texttt{every\_fault\_in\_every\_state\_ends\_in\_fail\_and\_stays\_stopped}}\newline selvedge-watch \mbox{\texttt{tests/resume.rs}}: \mbox{\texttt{thousands\_of\_sequences\_resume\_byte\_identically}}\newline selvedge-watch \mbox{\texttt{tests/resume.rs}}: \mbox{\texttt{the\_controller\_resumes\_a\_thousand\_sequences\_byte\_identically}}\newline selvedge-watch \mbox{\texttt{tests/schedule.rs}}: \mbox{\texttt{random\_schedules\_keep\_the\_fail\_closed\_rules}}
\item[R5] selvedge-envelope \mbox{\texttt{tests/vectors.rs}}: \mbox{\texttt{comparability\_from\_the\_gpu\_table}}\newline selvedge-envelope \mbox{\texttt{tests/vectors.rs}}: \mbox{\texttt{comparability\_prefers\_compute\_capability}}\newline selvedge-envelope \mbox{\texttt{tests/vectors.rs}}: \mbox{\texttt{comparability\_settings\_and\_missing\_members}}
\item[R6] selvedge-watch \mbox{\texttt{tests/record.rs}}: \mbox{\texttt{each\_rule\_has\_a\_refusing\_fixture}}\newline selvedge-watch \mbox{\texttt{tests/record.rs}}: \mbox{\texttt{a\_record\_that\_ends\_mid\_incident\_is\_not\_resumable}}\newline selvedge-watch \mbox{\texttt{tests/controller.rs}}: \mbox{\texttt{resume\_waits\_for\_the\_pass\_entry\_to\_be\_durable}}\newline selvedge-watch \mbox{\texttt{tests/controller.rs}}: \mbox{\texttt{nothing\_after\_fail\_produces\_a\_resume}}
\end{description}
}

\end{document}